\documentclass[preprint,12pt]{elsarticle}
\usepackage{etoolbox}
\makeatletter
\def\ps@pprintTitle{%
	\let\@oddhead\@empty
	\let\@evenhead\@empty
	\def\@oddfoot{\reset@font\hfil\thepage\hfil}
	\let\@evenfoot\@oddfoot
}
\makeatother
\usepackage{bm}
\usepackage{float}
\usepackage{graphics}
\usepackage{amsmath, amsthm, amssymb}
\usepackage{natbib}
\usepackage{caption}
\usepackage[colorlinks=true]{hyperref}
\usepackage{lscape}
\usepackage{float}
\usepackage[utf8]{inputenc} 
\usepackage{amsthm}

\usepackage{enumerate}
\usepackage{mathrsfs}
\usepackage{placeins}
\usepackage[inner=4cm,outer=2cm]{geometry}
\usepackage{graphicx}
\usepackage{amsfonts}
\usepackage{verbatim}
\usepackage{amssymb}
\usepackage{amsthm,multirow}
\usepackage{orcidlink}

\newtheorem{thm}{Theorem}[section]

\theoremstyle{definition}
\newtheorem{defn}{Definition}[section]
\newtheorem{ex}{Example}[section]

\theoremstyle{remark}
\newtheorem{rem}{Remark}[section]

\theoremstyle{properties}

\theoremstyle{Examples}

\numberwithin{equation}{section}

\usepackage[mathscr]{euscript}
\usepackage{geometry} 
\usepackage{graphicx,lscape} 
\usepackage{booktabs} 
\usepackage{bigstrut}
\usepackage{array} 
\usepackage{paralist} 
\usepackage{verbatim} 
\usepackage{subfig} 
\biboptions{comma,round,authoryear}
\begin{document}
\begin{frontmatter}
	\title{\textbf{Further Results on Inverse Stochastic Dominance and their Implications on Quantile-based Poverty Measures}}
	\author[a]{N. Unnikrishnan Nair \orcidlink{0000-0002-4750-2142}, S. M. Sunoj \orcidlink{0000-0002-6227-1506}\corref{cor1}}
	\ead[a]{unnikrishnannair4@gmail.com, smsunoj@cusat.ac.in}
	\author[b]{Haritha N Haridas \orcidlink{0009-0002-3430-2368}}
	\ead[b]{harithanh@farookcollege.ac.in}
	
	\cortext[cor1]{Corresponding author}
	
	\address[a]{Department of Statistics, Cochin University of Science and Technology, Cochin 682 022, Kerala, India}
	\address[b]{Department of Statistics, Farook College (Autonomous), Kozhikode 673 632, Kerala, India}
	
	
	\begin{abstract}
	The concept of inverse stochastic dominance (ISD) has been found to be of immense applications in comparing distributions in income and welfare analysis in economics and in many other fields.  In the present work we propose some new properties of ISD.  Further the relationships ISD has with various poverty measures derived in the quantile forms are investigated.
	\end{abstract}
	
		
\end{frontmatter}

\section{Introduction}

The significant components of the social welfare analysis of a population are to propose criteria that enable the ranking of distributions pertaining to economic variables like income, wealth consumption, wages, etc. and to derive modalities to implement them.  Comparison of the behaviour of such variables over different periods of time of a population or aspects at the same time of different populations or regions or subgroups are essential to initiate economic reforms and to assess the effectiveness in the already implemented programmes.  The improvement of a society in terms of inequality, poverty and welfare is the goal of many administrative reforms, which is often facilitated through ordering of various income profiles.  However, the conclusions arrived at from the approach often vary with the type of measure chosen for the purpose and the parameters used for their computation.  The concept of stochastic dominance was found to be an efficient tool in the comparison of distribution of economic variables like wages, income, consumption, etc. and to decide whether one distribution is better than the other and also to get an estimate of the extent to which they differ.  From the early stages of development of the stochastic dominance in economics and finance, its applications have spread over to other domains as well.  Some such fields are portfolio diversification, portfolio insurance, equilibrium pricing models, optimum use of inputs in agriculture, comparison of statistical estimators, wage distribution, performance of mutual funds, decision theory, quantile regression and production process control.  See for example, the works of \citet{wang1998ordering}, \citet{zoli2002inverse}, \citet{maasoumi2005robust}, \citet{denuit2006actuarial}, \citet{bai2011test}, \citet{quiggin1993generalized}, \citet{donald2016improving}, \citet{aaberge2021ranking}, and their references.\\

Since a probablity distribution can be represented equivalently by its distribution function or quantile function, all kinds of statistical methods can be expressed in terms of either of these functions and hence stochastic dominance theory is no exception.  Basically, there are two approaches to stochastic dominance theory, one using distribution functions and the other employing quantile functions, the former being introduced by \citet{quirk1962admissibility} and popularized by the work of \citet{hadar1969rules}.  In the present paper we discuss the quantile-based version called the inverse stochastic dominance (ISD) as it makes use of the inverse of the distribution function and the object of comparison is the quantile functions or their integrals at the 100$u$\%, $0 \leq u \leq 1$, points of the concerned distributions.  The formal definitions of the two modes of dominance are given in Section 2.  In the alternative approaches, the direct stochastic dominance employs an expected utility representation of social preferences involving higher degree criteria, while the ISD marks a social preference which is rank dependent.  Except in the first two dominance orderings, the two kinds of dominance do not necessarily give the same results so that further investigations are required to explain the reasons for the differences.\\

Across all countries and regions the prevalence of poverty which impacts the social fabric negatively, is widely recognized.  Elimination of the poor is a goal that is being tried and towards the attainment of this objective, the extent and nature of poverty are to be diagnosed and measured.  Further implementation of the policies to reduce poverty and assessment of their effectiveness also require necessary tools.  Various indices for poverty measurement developed for the purpose are based on the income distribution represented by its distribution function and satisfy several criteria like normalization, symmetry, continuity, focus, monotnicity, scale independence, decomposability etc.  Traditionally most of the poverty measures (discussed in Section 3) are built up on certain relationships with the distribution function.  Although quantile functions have an equal scope in being considered as models of income, attempts in this direction have been slow and recent.  The fact that there exists several quantile functions that have simple forms that are flexible enough to accommodate variety of shapes and possess many special properties not shared by distribution functions make their inclusion enrich the set of candidate models for income analysis.  Many important quantile functions do not have tractable distribution functions and hence the existing poverty measures can only be studied numerically, call for the conversion of these measures in terms of quantile functions to analyse them analytically for better insight into their properties and interpretations.  Accordingly, \citet{nair2025revisiting} proposed quantile-based measures of poverty by deriving equivalent forms for all the existing poverty metrics and obtained several new properties that are not easy to derive by the distribution function based definitions.  This has opened up scope for investigating the link between the quantile oriented measures and inverse stochastic dominance.  The present paper is an attempt in this direction.  Since the usual stochastic dominance is not equivalent to its inverted counterpart, we expect in our endeavor that we get some new results and scope for a new methodology consequent on the new approach.  Further our search for connecting inverse stochastic dominance order with other related transforms in convex analysis, lead to new distributions that are of interest to poverty analysis and further research.  Some of the results become much easier to prove in the quantile function approach than its distribution function counterpart.  Further the manipulation of $n$th order stochastic dominance using distribution function requires the existence of the $(n - 1)$th order expected value of the distribution, whereas the $n$th order ISD needs only the existence of the mean.  This is an important advantage in cases where the higher order moments do not exist.\\

The present work consists of five sections.  Following the present introductory remarks, in Section 2, we investigate the possibility of finding some new results on inverted stochastic dominance of higher orders.  We make use of the relationship ISD has with Fenchel transforms in this attempt.  In Section 3 we consider the implications between quantile based poverty measures and ISD by considering the important addively separable and rank-based poverty measures in literature.  The next section deals with the link between deprivation profile and primary metrics like, income gap ratio, Gini index for the poor, etc with ISD.  Our study ends with Section 5 which is a brief conlusion.

\section{Inverse Stochastic Dominance}

Let $(\Omega, \mathfrak{B}, \mathcal{P})$ be a probability space in which $X$ and $Y$ are continuous non-negative random variables representing incomes with distribution function $F(x)$ and $G(x)$ with finite expectations.

\begin{defn}
	We say that $G(x)$ stochastically dominate $F(x)$ at order $n$ denoted by $G \geq_{n} F$ if
	\begin{equation}\label{2.1}
		G_n (x) \leq F_n (x)
	\end{equation}
	for every $x$ in $\mathbb{R}_{+}$ with strict inequality in \eqref{2.1} for at least one $x$, where
	\begin{equation}\label{2.2}
		F_n(x) = \int_{0}^{x}{F_{n - 1}(t)dt}, \; n = 2, 3, \cdots
	\end{equation} 
	and $F_1 (x) = F(x)$ and a similar definition for $G_n (x)$.
\end{defn}

When $n = 1$, we have the first order stochastic dominance (FSD)
\begin{equation}\label{2.3}
	G \geq_1 F \; \Leftrightarrow G(x) \;\leq F(x)
\end{equation}
with strict inequality for at least one $x$.  When $X$ and $Y$ represent the incomes in the populations in which $x = z$ is the poverty line, with individuals where income is below $z$ is considered poor, $F \leq G$ is interpreted by saying that the proportion of the poor in $G$ is at least as great as those in $F$.  Thus FSD serves as a criterion to compare the levels of poverty and other characteristics of the income distributions of two populations.  However, when the distribution functions cross each other, \eqref{2.3} ceases to be of use for comparison purposes and in such cases the second order stochastic dominance (SSD) 
\begin{equation}\label{2.4}
	G \geq_2 F \; \Leftrightarrow \; G_1 (x) \leq F_1 (x) = \int_{0}^{x}{G(t)dt} \leq \int_{0}^{x}{F(t)dt}
\end{equation}
is generally utilized.  It is variously interpreted as the area under $G(x)$ from $(0, x)$ is less than the corresponding area under $F(x)$, the average poverty gap from $z$ in $G$ is greater than that in $F$, etc.  A detailed review of the stochastic dominance concept and its relation with poverty, welfare and inequality is well documented in \citet{garcia2019review} and \citet{zheng2023poverty} and their references.\\

Just as a distribution function $F(x)$ can specify the distribution of $X$, the quantile function
\begin{equation}\label{2.5}
	F^{-1} (u) = \inf \{x| F(x) \geq u\}, \; 0 \leq u \leq 1
\end{equation}
can also characterize the distribution and carry out all forms of analysis as done utilizing $F(x)$, see \citet{nair2013quantile} for further details.  Thus the notion of stochastic dominance can also be described in terms of quantile functions as initiated by \citet{levy1992stochastic} and comprehensively discussed by \citet{muliere1989note} for ranking income distributions.

\begin{defn}
	The random variable $Y$ has inverse stochastic dominance (ISD) of order $n$ over a random variable $X$ denoted by $G^{-1} \geq_n F^{-1}$ if their respective quantile functions $G^{-1}(u)$ and $F^{-1}(u)$ satisfy
	\begin{equation}\label{2.6}
		G^{-1}_n(u) \geq F^{-1}_n(u), \; n = 2, 3, \cdots
	\end{equation}
	for all $0 \leq u \leq 1$ and strict inequality in \eqref{2.6} for at least one $u$ when $F^{-1}_1 (u) = F^{-1} (u)$, $G^{-1}_1 (u) = G^{-1} (u)$ and 
	\begin{equation}\label{2.7}
		F^{-1}_n (u) = \int_{0}^{u}{F^{-1}_{n - 1}(p)dp}, \; n = 2, 3, \cdots
	\end{equation}
	and a similar representation for $G^{-1}_n (u)$.
\end{defn}    

For $n = 1$, we have the first inverse stochastic dominance (FISD), $G$ inversely dominate $F$, denoted by $G^{-1} \geq_1 F^{-1}$ and compares the relative positions of individuals in $F$ and $G$ saying that the level of income in each position in $G$ is at least as high as the level of income in the same position in $F$.  Inspite of the difference in interpretation the orderings $G \leq_1 F$ and $G^{-1} \geq_1 F^{-1}$ are equivalent both being the usual stochastic ordering in statistics.  The second inverse stochastic dominance (SISD) of $G$ over $F$ results when
\[
\int_{0}^{u}{G^{-1}(p)dp} \geq \int_{0}^{u}{F^{-1}(p)dp}
\]
denoted by $G^{-1} \geq_2 F^{-1}$.  The generalized Lorenz curve of $X$ is $GL_F (u) = \int_{0}^{u}{F^{-1}(p)dp}$ and a similar definition for $G$, render the generalized Lorenz ordering $GL_F (u) \geq GL_G (u)$ for all $u$ in $(0, 1)$.  It is easy to see that the generalized Lorenz ordering is equivalent to SISD \citep{atkinson1987measurement}.  It is shown in \citet{muliere1989note} that the ISD, $G^{-1} \geq_n F^{-1}$ form a sequence of finer orderings in the sense that 
\[
G^{-1} \geq_{n - 1} F^{-1} \; \Rightarrow \; G^{-1} \geq_{n} F^{-1}, \; n = 2, 3, \cdots
\] 
and further, the reverse implication may not hold.  It appears that the conditions under which $\geq_{n}$ can imply $\geq_{n - 1}$ have not been investigated in literature.  Our next theorem addresses this issue.

\begin{thm}\label{thm2.1}
	If $G^{-1} \geq_{n} F^{-1}$ holds and $\frac{\int_{0}^{u}{G^{-1}_{n - 1}(p)dp}}{\int_{0}^{u}{F^{-1}_{n - 1}(p)dp}}$ is increasing in $u$, then $G^{-1} \geq_{n} F^{-1} \; \Rightarrow \; G^{-1} \geq_{n - 1} F^{-1}$.
	\begin{proof}
		Since $G^{-1} \geq_{n} F^{-1}$, we have $\frac{G^{-1}_{n}(u)}{F^{-1}_{n}(u)} \geq 1$, with strict inequality for at least one $u$.  Also,
		\[
		\frac{\int_{0}^{u}{G^{-1}_{n - 1}(p)dp}}{\int_{0}^{u}{F^{-1}_{n - 1}(p)dp}} \; \text{is increasing in }u \; \Rightarrow \; \frac{d}{du} \left(\frac{\int_{0}^{u}{G^{-1}_{n - 1}(p)dp}}{\int_{0}^{u}{F^{-1}_{n - 1}(p)dp}}\right) \geq 0
		\]
		\[
		\Rightarrow \; G^{-1}_{n - 1}(u) \int_{0}^{u}{F^{-1}_{n - 1} (p)dp} \geq F^{-1}_{n - 1}(u) \int_{0}^{u}{G^{-1}_{n - 1} (p)dp}
		\]
		\[
		\Rightarrow \; \frac{G^{-1}_{n - 1}(u)}{F^{-1}_{n - 1}(u)} \geq \frac{\int_{0}^{u}{G^{-1}_{n - 1}(p)dp}}{\int_{0}^{u}{F^{-1}_{n - 1}(p)dp}} = \frac{G^{-1}_{n}(u)}{F^{-1}_{n}(u)} \geq 1
		\]
		giving $G^{-1}_{n - 1}(u) \geq F^{-1}_{n - 1}(u)$ for all $u$ and strict inequality for at least one $u$.  This proves the theorem.
	\end{proof}
\end{thm}
\begin{ex}\label{ex2.1}
	Let $X$ follow the Govindarajulu distribution \citep{nair2012govindarajulu} with quantile function $F^{-1}(u) = (\delta + 1) u^{\delta} - \delta u^{\delta + 1}, \; \delta > 0$ and $Y$ be distributed as power law $G^{-1}(u) = (\delta + 2) u^{\delta}, \delta > 0$.  Then
	\[
	\int_{0}^{u}{F^{-1}(p)dp} = u^{\delta + 1} - \frac{\delta}{\delta + 2} u^{\delta + 2} \; \text{and} \; \int_{0}^{u}{G^{-1}(p)dp} = \frac{\delta + 2}{\delta + 1} u^{\delta + 1}
	\]
	and
	\[
	\int_{0}^{u}{G^{-1}(p)dp} - \int_{0}^{u}{F^{-1}(p)dp} = \frac{u^{\delta + 1}}{\delta + 1} + \frac{\delta}{\delta + 2} u^{\delta + 2} \geq 0
	\]
	showing that $G^{-1} \geq_2 F^{-1}$.  Also
	\[
	\frac{\int_{0}^{u}{G^{-1}(p)dp}}{\int_{0}^{u}{F^{-1}(p)dp}} = \frac{\delta + 2}{(\delta + 1)\left(1 - \frac{\delta}{\delta + 2}u\right)}
	\]
	is an increasing function of $u$.  Hence by Theorem 2.1, $G^{-1} \geq_1 F^{-1}$.  Infact we see that $\frac{G^{-1}(u)}{F^{-1}(u)} = \frac{\delta + 2}{(\delta + 1) - \delta u} > 1$ which also verifies that $G^{-1} \geq_1 F^{-1}$.  \hfill \qedsymbol
\end{ex}

\begin{ex}
	We present a numerical example consisting of two data sets of incomes following quantile functions $F^{-1}$ and $G^{-1}$ and their percentiles (see Table \ref{tab1}), for the purpose of illustrating Theorem \ref{thm2.1}.
	\begin{table}[h]
		\centering
		\caption{Percentage points of $F$ and $G$}
		\small
		\begin{tabular}{ccccccccccc}
			\hline
			$u$          & 0.05  & 0.10 & 0.15  & 0.20 & 0.25  & 0.30 & 0.35  & 0.40 & 0.45  & 0.50 \\ \hline
			1000$F^{-1}$ & 5     & 20   & 45    & 80   & 125   & 180  & 245   & 320  & 405   & 500  \\ \hline
			1000$G^{-1}$ & 97.5  & 190  & 277.5 & 360  & 437.5 & 510  & 577.5 & 640  & 697.5 & 750  \\ \hline \hline
			$u$          & 0.55  & 0.60 & 0.65  & 0.70 & 0.75  & 0.80 & 0.85  & 0.90 & 0.95  & 1.00 \\ \hline
			1000$F^{-1}$ & 605   & 720  & 845   & 980  & 1115  & 1280 & 1445  & 1620 & 1805  & 2000 \\ \hline
			1000$G^{-1}$ & 797.5 & 840  & 877.5 & 910  & 937.5 & 960  & 977.5 & 990  & 997.5 & 1000 \\ \hline
		\end{tabular}\label{tab1}
	\end{table}
	The graphs of the quantile functions given in Figure \ref{fig1} shows that they are intersecting and hence $G^{-1}$ is not inversely stochastic dominant over $F^{-1}$.\\
	\begin{figure}[H]
		\centering
		\includegraphics[width=0.85\linewidth]{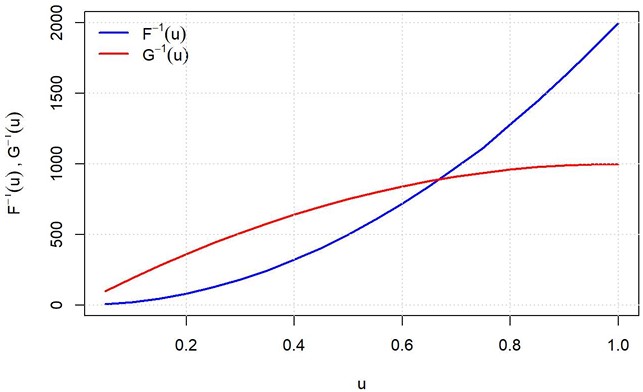}
		\caption{\textit{Quantile functions, $F^{-1}(u)$ and $G^{-1}(u)$} }
		\label{fig1}
	\end{figure}
	
	Notice that the distributions that represent the above data are $G^{-1}(u) = K \left((\lambda + 1)u^{\lambda} - \lambda u^{\lambda + 1}\right)$ with $\lambda = 1, K = 1$ and $F^{-1}(u) = \alpha u^{\beta}$ with $\alpha = 2$ and $\beta = 2$.  Upto the 67th percentage point $G^{-1}(u)$ has lesser income than $F^{-1}(u)$, after which the inequality changes.\\
	
	In the absence to stochastic dominance between $F^{-1}$ and $G^{-1}$, we have calculated $F^{-1}_2 (u) = \int_{0}^{u} {F^{-1}(p)dp}$ and $G^{-1}_2 (u) = \int_{0}^{u} {G^{-1}(p)dp}$ to arrive at the values exhibited in Table 2.
	\begin{table}[h]
		\centering
		\caption{Values of $F^{-1}_2$ and $G^{-1}_2$}
		\small
		\begin{tabular}{ccccccccccc}
			\hline
			$u$          & 0.05  & 0.10 & 0.15  & 0.20 & 0.25  & 0.30 & 0.35  & 0.40 & 0.45  & 0.50 \\ \hline
			1000$F^{-1}_2$ & 1     & 7   & 23    & 53   & 104   & 180  & 286   & 427  & 608   & 833  \\ \hline
			1000$G^{-1}_2$ & 21  & 97  & 214 & 373  & 573 & 810  & 1082 & 1487  & 1722 & 2083  \\ \hline 
			$\frac{G^{-1}_2 (u)}{F^{-1}_2 (u)}$ & 21 & 13.9 & 9.3 & 7.0 & 5.5 & 4.5 & 3.8 & 3.5 & 2.8 & 2.5 \\ \hline \hline
			$u$          & 0.55  & 0.60 & 0.65  & 0.70 & 0.75  & 0.80 & 0.85  & 0.90 & 0.95  & 1.00 \\ \hline
			1000$F^{-1}_2$ & 1109   & 1440  & 1831   & 2287  & 2813  & 3413 & 4094  & 4860 & 5716  & 6667 \\ \hline
			1000$G^{-1}$ & 2470 & 2880  & 3310 & 3757  & 4219 & 4693  & 5228 & 5670  & 6267 & 6867 \\ \hline
			$\frac{G^{-1}_2 (u)}{F^{-1}_2 (u)}$ & 2.2 & 2.0 & 1.8 & 1.6 & 1.5 & 1.4 & 1.3 & 1.2 & 1.1 & 1.0 \\ \hline
		\end{tabular}\label{tab2}
	\end{table}
	It can be seen from Table \ref{tab2} and Figure \ref{fig2} that $G^{-1}_2 (u)$ curve is above that $F^{-1}_2 (u)$ for all $u$ and hence $G^{-1}_2$ is inverse stochastically dominant of order 2 over $F^{-1}_2$.  Also the third row of the Table giving the ratio of $G^{-1}_2$ to $F^{-1}_2$ demonstrates that it is decreasing and hence do not meet the condition in Theorem \ref{thm2.1} for the first order inverse stochastic dominance. \hfill \qedsymbol\\
	\begin{figure}[H]
		\centering
		\includegraphics[width=0.85\linewidth]{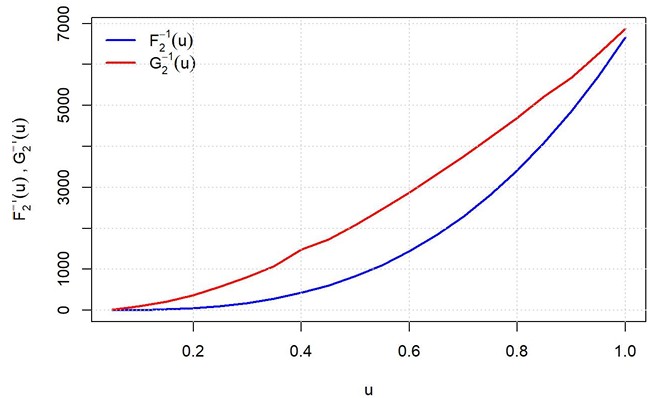}
		\caption{\textit{Stochastic dominance of $G^{-1}_2$} }
		\label{fig2}
	\end{figure}
\end{ex}

	A further interpretation of the higher order ISD is the following.  The $r$th L-moment of the truncated incomes $(X | X \leq x)$ below a poverty level $x$ is \citep{nair2013quantile}
\[
m_r (x) = \sum_{k = 0}^{r - 1}(-1)^k {\binom{r - 1}{k}}^2 \int_{0}^{x}{t \left(\frac{F(t)}{F(x)}\right)^{r - k - 1} \left(1 - \frac{F(t)}{F(x)}\right)^k \frac{f(t)}{F(x)}dt}
\]
which when expressed in terms of quantiles become
\begin{equation}\label{2.8n}
	M_r (u) = m_r \left(F^{-1}(u)\right) = \sum_{k = 0}^{r - 1} {\frac{(- 1)^k {\binom{r - 1}{k}}^2}{u^r}} \int_{0}^{u}{p^{r - k - 1} (u - p)^k F^{-1}(p)dp}, \; p = F(t).
\end{equation}
In particular
\[
M_1 (u) = u^{-1} \int_{0}^{u}{F^{-1}(p)dp} \quad \text{and} \quad M_2 (u) = u^{-2}\int_{0}^{u}{(2 p - u)F^{-1}(p)dp}.
\]
Recalling \eqref{3.7},
\begin{equation}\label{2.9n}
	F^{-1}_n (u) = \frac{1}{(n - 2)!}\int_{0}^{u}{(u - p)^{n - 2} F^{-1}(p)dp}, \; 0 \leq u \leq 1, n = 2, 3, \cdots.
\end{equation}
With specialised values in \eqref{2.8n} and \eqref{2.9n} we conclude that
\[
F^{-1}_2 (u) = \int_{0}^{u}{F^{-1}(p)dp} = u M_F (u)
\]
where $M_F (u) = E(X | X \leq x)$ in quantile formulation $x = F^{-1}(u)$, and
\begin{equation}\label{2.10n}
	F^{-1}_3 (u) = \int_{0}^{u}{F^{-1}_2 (p)dp} = \int_{0}^{u}{(u - p)F^{-1}(p) dp}.
\end{equation}
Denoting $\Delta (u)$ as the quantile-based Gini's mean difference for the poor obtained from the definition
\[
\Delta (x) = 2\int_{0}^{x} {\frac{F(t)}{F(x)}\left(1 - \frac{F(t)}{F(x)}\right)dt}
\]
by setting $x = F^{-1}(u)$ and $t = F^{-1}(p)$ to find
\[
\Delta (u) = \frac{2}{u^2} \int_{0}^{u}{(2p - u)F^{-1}(p)dp}.
\]
The above results mean that
\begin{itemize}
	\item [(i)]
	the first order ISD, $F^{-1} \geq G^{-1}$ is a comparison of the 100$u\%$ points of the distributions $F$ and $G$
	\item [(ii)]
	the second order ISD, $F^{-1} \geq_2 G^{-1}$ is the comparison of the means $E(X|X \leq x)$ and $E(Y| Y \leq x)$ of $F$ and $G$ at $x = F^{-1}(u)$.
	\item [(iii)]
	to interpret the third order ISD we require the evaluation of $F^{-1}_3 (u)$.  We have from \eqref{2.9n},
	\begin{eqnarray*}
		F^{-1}_3 (u) & = & \int_{0}^{u}{(u - p)F^{-1}(p)dp} \\
		& = & u \left(u \; m_F (u)\right) - \frac{1}{2}\left(\frac{u^2}{2} \Delta_F (u) + u^2 m^2_F (u)\right) \\
		& = & \frac{u^2}{2} \left[m_F (u) - \frac{\Delta_F(u)}{2}\right] \\
		& = & \frac{u^2}{2} m_F (u) \left[1 - \frac{g_F(u)}{4}\right]
	\end{eqnarray*}
	where $g_F(u) = \frac{2 \Delta_F (u)}{m_F (u)}$ is the Gini index for the poor.  Thus 
	\[
	F^{-1} \geq_3 G^{-1} \; \Rightarrow \; m_F (u) \left[1 - \frac{g_F (u)}{4}\right] \geq m_G (u) \left[1 - \frac{g_G (u)}{4}\right]
	\]
	showing that the increase in the mean and decrease in the dispersion (as described by $\Delta(u)$) contribute to the dominance of the concerned distribution.\\
	
	For higher order ISD, the values of $M_r (u)$ from \eqref{2.8n} for higher values of $r$ and higher values of $F^{-1}_n$ from \eqref{2.9n} can be used to find similar inequalities concerning $F^{-1} \geq_n G^{-1}$.  We notice that as the dominance order is increased it is the corresponding higher moments of distribution of the poor gets involved in the criteria.  The advantage of the above result is that it gives an alternative methodology to verify ISD in terms of the L-moments which is sometimes easier than comparing integrals of distribution (quantile) functions.\\
	\end{itemize}


It is well known that the first and second dominace criteria using the distribution functions and the quantile functions are equivalent and that the higher order relations $G \geq _n F$ and $G^{-1} \geq_n F^{-1}$ differ for $n > 2$.  In this context we examine the definitions as the functions $F_n (x)$ and $F_n ^{-1} (x)$ in \eqref{2.2} and \eqref{2.7} more closely and their consequences.\\

When $n = 2$ in \eqref{2.7},
\[
F^{-1}_2 (u) = \int_{0}^{u}{{F^{-1}_1 (p) dp}} = \int_{0}^{u} {F^{-1}(p)dp}.
\]
Obviously $F^{-1}_2$ is an increasing function in $u \in (0, 1)$ and is continuous being a differentiable function.  Further, 
\[
 \int_{0}^{u}{{F^{-1}(p) dp}} \leq \int_{0}^{1} {F^{-1}(p)dp} = E(X) < \infty
\]
so that $F^{-1}_2$ is bounded above and measurable being continuous and increasing.  Defining the probability space $(\Omega_1, \mathcal{B}_1, \mathcal{P}_1)$ with $\Omega_1 = (0, 1)$ and $\mathcal{B}_1$ the Borel field of subsets of $\Omega_1$ and $\mathcal{P}_1$ the Lebesgue measure, the definition
\[
F^{*}_2 (x) = \inf \left[u \in (0, 1)| F^{-1}_2 (u) > x\right], x > 0,
\]
leads to $F^{-1}_2 (u) \leq x \Leftrightarrow F^{*}_2 (x) \geq u$ so that $F^{*}_2 (x)$ is the distribution function corresponding to the quantile function $F^{-1}_2 (u)$.  Since $F^{-1}_2 (u)$ is a quantile function, the same type of argument leads to $F^{-1}_3$ as a quantile function with distribution function $F^{*}_3 (x)$.  Thus by induction, we have the following theorem

\begin{thm}\label{thm2.2}
	The functional $F^{-1}_n (u) = \int_{0}^{u}{F^{-1}_{n - 1} (p) dp}$ is the quantile function of a continuous non-negative random variable $X_n$ whose distribution function is
	\[
	F^{*}_n (x) = \inf \left[u \in (0, 1) | F^{-1}_n (u) > x \right], \; x > 0, \; n = 1, 2, \cdots
	\]
	with $F^{*}_1 (x) = F(x)$.
\end{thm}
\begin{rem}\label{rem2.1}
	The distribution functions $F_n (x)$ and $F^{*}_n (x)$ are identical for $n = 1$ and for $n \geq 2$, they may be different.  This explains why only $G \geq_{n} F$ and $G^{-1} \geq_{n} F^{-1}$ are equivalent for $n = 1, 2$ and different for $n > 2$.
\end{rem}
\begin{ex}\label{ex2.2}
	Consider the power distribution $F(x) = \left(\frac{x}{\alpha}\right)^{\beta}, \; 0 \leq x \leq \alpha, \; \alpha, \beta > 0$ with quantile function $F^{-1}(u) = \alpha u^{1/\beta}, \; 0 \leq u \leq 1$.  By direct calculation, 
	\[
	F_n (x) = \frac{x^{\beta + n - 1}}{x^{\beta} (\beta + 1)(\beta + 2) \cdots, (\beta + n - 1)}, \; n = 2, 3, \cdots
	\]
	\[
	F^{-1}_n (u) = \frac{\alpha \beta^n u^{\frac{1}{\beta} + n -1}}{(1 + \beta)(1 + 2 \beta) \cdots (1 + (n - 1)\beta)}, \; n = 2, 3, \cdots
	\]
	and 
	\[
	F^{*}_n (x) = \left(\frac{(1 + \beta)(1 + 2 \beta) \cdots (1 + (n - 1)\beta)}{\alpha \beta^{n - 1}}\right)^{\frac{\beta}{n \beta + 1}}, \; n = 2, 3, \cdots  
	\]
	\hfill \qedsymbol  \\
	
	Since $F^{-1}_n$ is a quantile function, the same holds for $G^{-1}_n$ and hence,
	\begin{equation}\label{2.8}
		F^{-1} \geq_n G^{-1} \; \Leftrightarrow \; F^{-1}_{n - 1} \geq_1 G^{-1}_{n - 1}, \; n = 2, 3, \cdots
	\end{equation}
	so that the $n$th order ISD can be converted into a first order ISD between $F^{-1}_{n - 1}$ and $G^{-1}_{n - 1}$.  Since for any measurable function $a(x)$ we can write
	\[
	\int_{0}^{x}{a(x) dF_X(x)} = \int_{0}^{u}{a\left(F^{-1}_X (u)\right)du},
	\]
	where $u = F_X (x)$,
	\[
	E(X| X \leq x) = \frac{1}{F(x)}\int_{0}^{x}{t dF(t)} = \frac{1}{u} \int_{0}^{u}{F^{-1}(p)dp}.
	\]
	This gives
	\[
	\int_{0}^{u}{F^{-1}_k(p)dp} = u E\left(X_k| X_k \leq F^{-1}_k (u)\right)
	\]
	and hence the $(k + 1)$th order inverse stochastic dominance becomes
	\begin{equation}\label{2.9}
		G^{-1} \geq_{k + 1} F^{-1} \; \Leftrightarrow \; G^{-1}_{k + 1} \geq F^{-1}_{k + 1} \; \Leftrightarrow \; E\left(Y_k | Y_k \leq G^{-1}_k (u)\right) \geq E\left(X_k | X_k \leq F^{-1}_k (u)\right)
	\end{equation}
	where $Y_k$ is the random variable with distribution function $G^{*}_k$ defined analogously to $F^{*}_k$ or equivalentlywith quantile function $G^{-1}_k$.  Thus the problem of assertaining the $k$th order ISD reduces to that of comparing two expected values.
\end{ex}

A second approach to study the relationship between SD and ISD is through the notion of Legendre-Fenchel (LF) transforms.  Given a function $T(x): \mathbb{R} \to \mathbb{R}$, the LF transform of $T(x)$ is defined by the variational formula \citep{gushchin2017integrated}
\begin{equation}\label{2.10}
	LF(k) = \sup_{\substack{x \in \mathbb{R}}} \left(kx - T(x)\right)
\end{equation}
and is denoted by $LF(k) = \left(T(x)\right)^{*}$.  Aided by the definition \eqref{2.10} we can see that the LF transform of $\int_{0}^{x}{F_n (t)dt}$ is
\begin{eqnarray*}
	LF_n (u) = \sup_{\substack{x \in \mathbb{R}_+}} \left(ux - \int_{0}^{x}{F_n (t)dt}\right) & = & u F^{-1}_n (u) - \int_{0}^{u}{p F^{-1}_{n - 1} (p) dp}\\
	& = & \int_{0}^{u}{F^{-1}_{n} (p) dp}.
\end{eqnarray*}
This means that for each $n$, the LF transform of $F_n (x)$ is $F^{-1}_n (u)$.  It is not difficult to see that the converse also is true, so that 
\[
LF_n (x) = \int_{0}^{x}{F_n (t)dt} = \sup_{\substack{u \in (0, 1)}} \left(ux - \int_{0}^{u}{F^{-1}_n (p)dp}\right).
\]
From the basic properties of Legendre-Fenchel transforms we conclude that 
\begin{itemize}
	\item [(i)] $F_n (x)$ and $F^{-1}_n (u)$ are convex functions in $(0, \infty)$ and in $(0, 1)$ respectively.
	\item [(ii)] $LF_n (0) = 0$ and $LF_n (1) = E\left(X_n\right)$, since $X_n$ is a non-negative random variable and $F_n (0) = 0$.
	\item [(iii)] The distribution function $F^{*} (x)$ considered in Theorem \ref{thm2.2} is related to the LF transform as
	\[
	F^{*}_n (x) = \inf_{\substack{x}} \left[x | LF_n (u) \geq u\right], x > 0
	\]
	or the inverse of $\int_{0}^{u}{F^{-1}_{n - 1}(p) dp}$.
	\item [(iv)] The generalized Lorenz curve of $X_n$ is $GL^{*}_n = \int_{0}^{u}{F^{-1}_n (p)dp}$ and similarly for $Y_n$, $GL^{Y}_n = \int_{0}^{u}{G^{-1}_n (p)dp}$.  Then we say that $X_n$ is smaller than $Y_n$ in generalized Lorenz order denoted by $X \geq_{GL_n} Y$ if $\int_{0}^{u}{G^{-1}_n (p)dp} \geq \int_{0}^{u}{F^{-1}_n (p)dp}$.  In terms of LF transform this means that 
	\[
	X \geq_{GL_n} Y \; \Leftrightarrow \; LF^Y_n (u) \geq LF^X_n (u)
	\]
	for each $n = 2, 3, \cdots$, where the superscript distinguishes the transforms of $X$ and $Y$.
\end{itemize}
\begin{rem}\label{rem2.2}
	In the case of the power distribution considered in Example \ref{ex2.2} the support of the iterated quantile function $F^{-1}_n (u)$ decreases with each $n = 2, 3, \cdots$   Thus some larger incomes are excluded from the income distribution when higher order dominance is considered.  Infact we have $\mu_n = E\left(X_n\right) = \frac{\alpha \beta ^{n + 1}}{(1 + \beta) (1 + 2 \beta) \cdots (1 + n \beta)}$ so that $E\left(X_n\right)$ decreases with $n$.  In general, the support of $X_n$ is $(0, \mu_{n - 1}), \; \mu_{n - 1} = E\left(X_{n - 1}\right), n = 2, 3, \cdots$.  Thus although we begin with the same support for $X$ and $Y$, eventually as $n$ increases the comparing distributions of $X_n$ and $Y_n$ may not have the same support.
\end{rem}

\section{Dominance and poverty}

In this section an atttempt is made to relate the concept of inverse stochastic dominance and its applicability to poverty comparisons of populations.  A general approach in poverty measurement is to aggregate information to derive a single number that reflect the overall poverty in the population.  By combining such poverty measures with dominance properties, it is hoped to impart robustness to the poverty orderings so involved.  In initiating such an attempt we follow the general approach proposed in \citet{atkinson1987measurement} and \citet{hagenaars1987class} by considering the additively separable aggregate poverty metrics of the form
\begin{equation}\label{3.1}
	A_F(z) = \int_{0}^{z}{a(x, z)dF(x)}.
\end{equation}
In this formulation, $a(x. z)$ is an individual poverty function interpreted as the depriviation suffered resulting from income $x$, such that $a(x, z) = 0$ for $x \geq z$ and as usual, $z$ is the povety line.  An important class of measures proposed by \citet{foster1984class}, called FGT indices,
\begin{equation}\label{3.2}
	A_F (z, n) = \int_{0}^{z}{\left(1 - \frac{x}{z}\right)^n dF(x)}, \; n = 0, 1, 2, \cdots
\end{equation}
In terms of the quantile function, $F^{-1} (u)$, the general form \eqref{3.1} takes the form
\[
A_F \left(F^{-1} (u)\right)  = \int_{0}^{u}{b(p, u)dp}
\]
where $F^{-1}(u)$ corresponds to the poverty line, meaning that those falling below the 100u\% point of the income distribution are considered poor and $b(p, u) = a\left(F^{-1}(u), F^{-1}(p)\right)$ in \eqref{3.1}.  Thus
\[
A_G \left(F^{-1}(u)\right) - A_F \left(F^{-1}(u)\right) = \int_{0}^{u}{b(p, u)\left[\frac{dG\left(F^{-1}(p)\right)}{dp} - 1\right]dp}.
\]
Integration by parts give
\[
A_G \left(F^{-1}(u)\right) - A_F \left(F^{-1}(u)\right) = -\int_{0}^{u}{\frac{d b(p, u)}{dp}\left[G\left(F^{-1}(p)\right) - p\right]dp},
\]
assuming $F(0) = G(0) = 0$.  Integration by parts again leads to
\[
A_G \left(F^{-1}(u)\right) - A_F \left(F^{-1}(u)\right) = \frac{db}{dp} \int\Big[p - G\left(F^{-1}(p)\right)\Big]_{0}^{u} - \int_{0}^{u}\frac{d^2b}{dp^2}\Big[\int p-G\left(F^{-1}(p)\right)\Big]dp
\]
\[
= \frac{db}{dp} \int_{0}^{u}\Big[p - G\left(F^{-1}(p)\right)\Big]dp - \int_{0}^{u}\frac{d^2b}{dp^2}\Big[\int p - G\left(F^{-1}(p)\right)\Big]dp.
\]
We notice that whenever $G^{-1}(u) \geq F^{-1}(u)$ we have $u \geq GF^{-1}(u)$ and 
\[
0 \leq \int_{0}^{u}{\left[p - G\left(F^{-1}(p)\right)\right]dp} \; \Leftrightarrow \; \int_{0}^{u}{G^{-1}(p)dp} \geq \int_{0}^{u}{F^{-1}(p)dp}
\]
for all $u \in (0, 1)$.  Thus we have the following implication.

\begin{thm}\label{thm3.1}
	The inverse stochastic dominance and the general poverty function satisfy the property
	\begin{equation}\label{3.3}
		A_F \left(F^{-1}(u)\right) \geq A_G \left(F^{-1}(u)\right) \; \Leftrightarrow \; G^{-1} \geq_1 F^{-1} \; \text{if} \quad \frac{db}{dp} < 0
	\end{equation}
	and
	\begin{equation}\label{3.4}
		A_F \left(F^{-1}(u)\right) \geq A_G \left(F^{-1}(u)\right) \; \Leftrightarrow \; G^{-1} \geq_2 F^{-1} \; \text{if} \quad \frac{db}{dp} > 0 \; \text{and} \; \frac{d^2b}{dp^2} < 0.
	\end{equation}
\end{thm}
\begin{rem}
	Theorem \ref{thm3.1} easily extends to the case $G^{-1} \geq_n F^{-1}$.  This can be summarised as
	\begin{equation}\label{3.5}
		A_F \left(F^{-1}(u)\right) \geq A_G \left(F^{-1}(u)\right) \; \Leftrightarrow \; G^{-1} \geq_n F^{-1} \; \text{if} \quad \sum_{j = 1}^{n} (-1)^n \frac{d^jb}{dp^j} \geq 0
	\end{equation}
	Although differ in interpretation, the above implications resemble those of \citet{atkinson1987measurement} when the distribution functions of incomes are considered.
\end{rem}

In the above discussions, the function $b(p, u)$ is interpreted as the deprivation suffered by an individual on account of an income equal to the 100$p$ percentage point of the income distribution when the poverty line is designated as the 100$u$ percentage point.  Theorem \ref{thm3.1} says that the equivalence \eqref{3.3} holds if $b(p, u)$ is decreasing in $p$ and \eqref{3.4} is true if $b(p, u)$ is increasing and concave in $p$.\\

\citet{muliere1989note} have shown that
\begin{equation}\label{3.6}
	F^{-1}_n (u) = \int_{0}^{u}\frac{(u - p)^{n - 1} dF^{-1}(p)dp}{(n - 1)!}
\end{equation}
which on integration by parts yields
\begin{equation}\label{3.7}
	F^{-1}_n (u) = \frac{1}{(n - 2)!}\int_{0}^{u} {(u - p)^{n - 2} dF^{-1}(p)dp}.
\end{equation}
We make use of the above formulas to find the implications between inverse stochastic dominance and the FGT indices expressed in quantile form 
\begin{equation}\label{3.8}
	B_F (u, n) = A_F \left(F^{-1}(u), n\right) = \frac{1}{\left(F^{-1}(u)\right)^n} \int_{0}^{u}{\left[F^{-1}(u) - F^{-1}(p)\right]^n dp}.
\end{equation}
At $n = 0, B_F (u, 0) = u$, the head count ratio, which is the proportion of the poor in the population, and $n = 1$ gives $B_F (u, 1) = u - \frac{1}{F^{-1}(u)} \int_{0}^{u}{F^{-1}(p)dp}$ the quantile-analogue of the poverty gap ratio (PGR), as the shortfall of the mean income of the poor from the poverty line.  We have the following order relation for FGT-$n$ indices.

\begin{defn}
	Let $X$ and $Y$ ne non-negative random variables representing incomes with distribution functions $F$ and $G$.  We say that $X$ or $F$ has larger FGT-$n$ index of pverty than $Y$ or $G$ denoted by $F \geq_{FGT-n} G$ if $B_F (u, n) \geq B_G (u, n)$ for all $0 < u < 1$ and $n = 0, 1, 2, \cdots$ and strict inequality for at least one $u$.
\end{defn}
\begin{ex}
	In this example, we illustrate how ISD can be asertained for real data when the income data and poverty function are represented by quantile functions.  This is accomplished by considering the per capita income of households in the Punjab and Haryana states in India available through the India Human Development Survey (IHDS) conducted in 2005.  \citet{varkey2026comparison} have shown that the two data sets follow the power-Pareto distribution with quantile function
	\[
	F^{-1}(u) = C \frac{u^{\lambda_1}}{(1 - u)^{\lambda_2}}, \; C, \lambda_1, \lambda_2 > 0; \; 0 < u < 1.
	\]
	This distribution seems to have appeared first in \citet{gilchrist2000statistical} and its properties were studied in detail in \citet{hankin2006new} and \citet{nair2013quantile}.  The method of L-moments (see \citet{nair2010moments}) was used to estimate the parameters that gave $C = 25275, \lambda_1 = 0.45$ and $\lambda_2 = 0.53$ for Punjab data and $C = 21482.5, \lambda_1 = 0.53$ and $\lambda_2 = 0.52$ for Haryana.  Denoting the Punjab model by suffix $P$ and Haryana model by suffix $H$, we have their income distributions as
	\[
	F^{-1}_P(u) = 25275 \frac{u^{0.45}}{(1 - u)^{0.53}}
	\]
	and
	\[
	F^{-1}_H(u) = 21482.5 \frac{u^{0.53}}{(1 - u)^{0.52}}.
	\]
	It can be seen that $F^{-1}_P\geq_1 F^{-1}_H$, see Figure \ref{fig3}.  From the above discussions it is seen that the first order ISD implies
	\begin{figure}[H]
		\centering
		\includegraphics[width=0.85\linewidth]{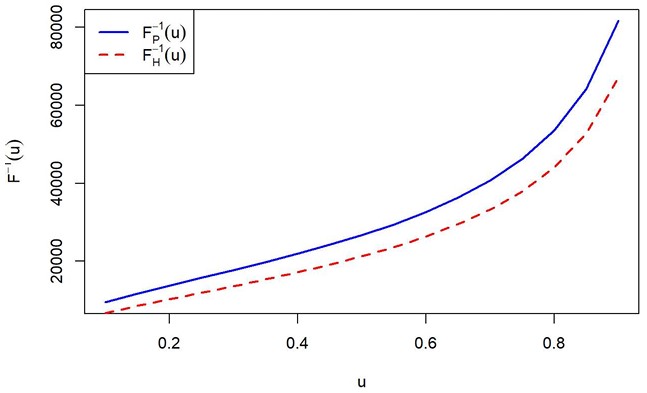}
		\caption{\textit{Stochastic dominance of $F^{-1}_P$ and $F^{-1}_H$} }
		\label{fig3}
	\end{figure}
	\[
	B_P (u, 1) = \frac{1}{F^{-1}_P(u)} \int_{0}^{u}{\left(F^{-1}_P(u) - F^{-1}_P(p)\right)dp} \geq B_H (u, 1) = \frac{1}{F^{-1}_H(u)} \int_{0}^{u}{\left(F^{-1}_H(u) - F^{-1}_H(p)\right)dp}.
	\]
	Table \ref{tab3} and Figure\ref{fig4} verify this fact with
	\[
	B_P (u, 1) = u - \frac{(1 - u)^{0.53}}{u^{0.45}}\int_{0}^{u}{\frac{p^{0.45}}{(1 - p)^{0.53}}dp}
	\]
	and
	\[
	B_H (u, 1) = u - \frac{(1 - u)^{0.52}}{u^{0.53}}\int_{0}^{u}{\frac{p^{0.53}}{(1 - p)^{0.52}}dp}.
	\]
	\begin{figure}[H]
		\centering
		\includegraphics[width=0.85\linewidth]{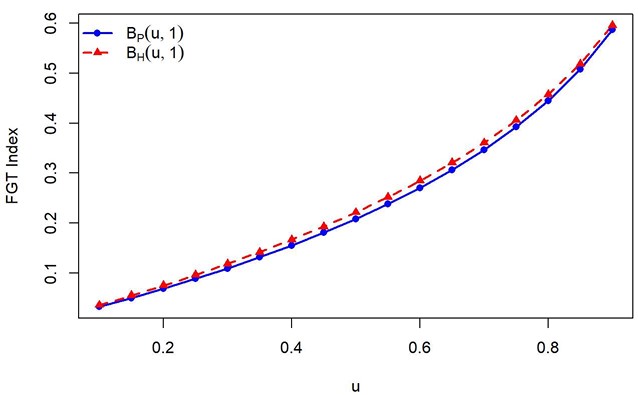}
		\caption{\textit{FGT indices of Punjab and Haryana data} }
		\label{fig4}
	\end{figure}
	\begin{table}[h]
		\centering
		\caption{FGT indices for Punjab and Haryana data}
		\small
		\begin{tabular}{ccccccccccc}
			\hline
			$u$   & 0.1  & 0.15 & 0.2  & 0.25 & 0.3  & 0.35 & 0.4  & 0.45 & 0.5  \\ \hline
			$B_H$ & 0.32 & 0.05 & 0.068 & 0.088 & 0.109  & 0.131 & 0.155 & 0.180 & 0.208  \\ \hline
			$B_P$ & 0.036 & 0.055 & 0.075 & 0.096 & 0.119 & 0.142 & 0.167 & 0.193 & 0.221 \\ \hline \hline
			$u$   & 0.55 & 0.60  & 0.65 & 0.70  & 0.75 & 0.80  & 0.85 & 0.90  &  \\ \hline
			$B_H$ & 0.238 & 0.270 & 0.301 & 0.347 & 0.392 & 0.445 & 0.508  & 0.688 &  \\ \hline
			$B_P$ & 0.251 & 0.285 & 0.321 & 0.361 & 0.406 & 0.457 & 0.519 & 0.696 & \\ \hline
		\end{tabular}\label{tab3}
	\end{table}
	The above illustration refers to the case when parametric models are fitted to the income distribution through the sample observations by estimaing the model parameters.  We have verified that the income distribution of the state of Punjab, India inverse stochastically dominate the income distribution of the state of Haryana, India.  Then based on our theorem on ISD, the poverty index of Punjab is greater than that of Haryana.  We can arrive at such a conclusion without calculating the FGT indices of both the states.  For a verification we have presented the FGT indices in Table 3, which supports our theoretical results.  \hfill \qedsymbol \\
	
	In an alternative approach, one can directly test for ISD from the sample observations.  A non-parametric test for the first or second order ISD has been proposed by \citet{bishop1989asymptotically} which also contain reference to earlier tests for the purpose.  Tests for higher orders are discussed in \citet{aaberge2007asymptotic} in the model dependent context. Robust inferential procedures of testing ISD initiated by \citet{andreoli2018robust} based on influence functions appears to be a recent work in the same direction.  Whether making use of the income distribution or not, our results in this and the next section allows drawing conclusion about the incidence of poverty as evidenced through various indices discussed in the present work.  If one wishes to estimate the quantile-based measures of poverty from the sample data, the methodology is to use the empirical quantile function
	\[
	F^{-1}_n (p) = \inf \left[x \mid F_n (x) \geq p\right], \; 0 \leq p \leq 1
	\]
	where 
	\begin{eqnarray*}
		F_n (x) & = & \frac{i}{n}, \; X_{i - 1: n} < x \leq X_{i: n}, i = 1, 2, \cdots, n - 1 \\
		& = & 0, \; x \leq X_{1: n} \\
		& = & 1, \;  x \geq X_{n: n},
	\end{eqnarray*}
	$n$ is the sample size and $X_{i: n}$ is the $i$th ordered observation.  Notice that $F^{-1}_n (p)$ is interpreted as a function $x_p$ such that the number of observations $\leq x_p$ is $\geq [np]$ and the number $> x_p$ is $[n(1 - p)]$.  One way to compute $x_p$ is, if $np$ is not an integer, round it upto the next higher integer $k$ and take $X_{k: n}$ as its value.  If $np$ is an integer, $x_p$ = $\frac{1}{2}\left[X_{k: n} + X_{k + 1: n}\right]$.  The estimate $X_{k: n}$ of $F^{-1}(p)$, possess many desirable properties as discussed in \citet{nair2013quantile}.   
\end{ex}




A similar poverty index proposed by \citet{clark1981indices} is
\[
C_{\beta}(t) = \frac{1}{\beta} \int_{0}^{t}{\left(1 - \left(\frac{x}{t}\right)^{\beta}\right)dF(x)}, \; \beta > 1
\]
where quantile analogue becomes
\begin{equation}\label{3.9}
	C_{\beta}(u) = C_{\beta}\left(F^{-1}(u)\right) = \frac{1}{\beta} \int_{0}^{u} {\left(1 - \left(\frac{F^{-1}(p)}{F^{-1}(u)}\right)^{\beta}\right) dp}.
\end{equation}
When $\beta = 0$ it reduces to the Watts measure, $\beta = 1$ gives the poverty gap ratio and for $\beta > 0$ it is the \citet{chakravarty1983ethically} index.  When $\beta = 2$,
\begin{equation}\label{3.10}
	C_2 (u) = \frac{1}{2 \left(F^{-1}(u)\right)^2} \int_{0}^{u}{\left[\left(F^{-1}(u)\right)^2 - \left(F^{-1}(p)\right)^2\right]dp}.
\end{equation}

\begin{defn}
	We say that the income distribution $F$ is smaller than $G$ in Clark, Hemming and Ulph poverty measure denoted by $F \leq_{CHU} G$ if $C_{\beta, F} (u) \leq C_{\beta, G} (u)$ for all $0 < u < 1$ and $\beta > 0$ and strict inequality for at least one $u$.
\end{defn}




It is to be noted that $F \leq_{FGT-n} G$ or $F \leq_{CHU} G$ does not imply $F^{-1} \geq_n G^{-1}$ for $n \leq 3$.  A second category of poverty measures are rank-based metrics that make use of a poor person's rank within the poor or whole population as an indicator of relative deprivation with a structural form
\begin{equation}\label{3.12}
	P(F, t) = \int_{0}^{t}{q(F, x, z)dF(x)}.
\end{equation}
The quantity $q(F, x, z)$ is linked to some other subsidiary measures of poverty, like the income gap ratio \citep{sen1976poverty}, $I_F (t) = 1 - \int_{0}^{t}{\frac{x dF(x)}{t}}$ or equivalently
\begin{equation}\label{3.13}
	i_F(u) = I\left(F^{-1}(u)\right) = 1 - \frac{1}{u F^{-1}(u)}\int_{0}^{u}{F^{-1}(p)dp}
\end{equation}
the average income of the poor, $\mu_F (t) = \frac{1}{F(t)}  \int_{0}^{t} {x dF(x)}$, or
\begin{equation}\label{3.14}
	m_F (u) = \mu_F \left(F^{-1}(u)\right) = \frac{1}{u}\int_{0}^{u}{F^{-1}(p)dp}
\end{equation}
and the Gini index of the poor $G_F(t) = 1 - \frac{2}{\mu_F (t)} \int_{0}^{t} {x \left(1 - \frac{F(x)}{F(t)}\right)\frac{f(x)}{F(t)}dx}$, or
\begin{equation}\label{3.15}
	g_F (u) = G_F \left(Q(u)\right) = 1 - \frac{2}{u^2 m_F (u)} \int_{0}^{u}{(u - p)F^{-1}(p) dp}.
\end{equation}
The connection these three measures have with ISD will be considered in the next section.\\

Some important poverty metrics in early literature exhibits the form \eqref{3.12} are \citet{sen1976poverty}, \citet{takayama1979poverty}, \citet{kakwani1980class}, \citet{thon1982poverty}, \citet{foster1984class}.  Among these, the more frequently addressed measure is that of \citet{sen1976poverty} and its modifications, especially that of \citet{shorrocks199811}.  The quantile form of the Sen index is given by \citep{nair2025revisiting}
\begin{equation}\label{3.16}
	S_F (u) = u \left[i_F (u) + (1 - i_F (u)) g_F (u)\right]
\end{equation}
where $i_F (u)$ and $g_F (u)$ are as in \eqref{3.13} and \eqref{3.15}.  Substituting \eqref{3.13} and \eqref{3.15} into \eqref{3.16} leaves,
\begin{equation}\label{3.17}
	S_F (u) = u - \frac{2}{u F^{-1}(u)} \int_{0}^{u} {(u - p)F^{-1}(p)dp}.
\end{equation}
Notice that \eqref{3.17} presents a new simple formula to calculate Sen index directly from the income distribution using its quantile function.  Another application is in estimation of $S_F (u)$ by plugging in some well known estimates of $F^{-1}(p)$ in \eqref{3.17} from a given set of sample values.  Moreover we get some new results involving Sen index that does not seem to exist in literature.

\begin{defn}
	We say that the income distribution $G$ has greater poverty than $F$ in the sense of Sen index, denoted by $G \geq_S F$ if $S_G (u) \geq S_F (u)$ for all $u$ in $(0, 1)$ and strict inequality for at least one $u$.
\end{defn}

\begin{thm}\label{thm3.5}
	A necessary and sufficient condition for $G \geq_S F$ to hold is that
	\[
	\frac{G^{-1}_1 (u)}{F^{-1}_1 (u)} \geq \frac{G^{-1}_3 (u)}{F^{-1}_3 (u)} \; \; \text{for all} \; \; u \; \text{in} \; (0, 1).
	\]
	Further if $G^{-1} \geq_3 F^{-1}$, then $G \geq_S F \; \Rightarrow \; G^{-1} \geq_1 F^{-1}$.
	\begin{proof}
		From \eqref{3.17}
		\[
		u - S_F (u) = \frac{2 F^{-1}_3 (u)}{u F^{-1}_1 (u)}
		\]
		and similarly
		\[
		u - S_G (u) = \frac{2 G^{-1}_3 (u)}{u G^{-1}_1 (u)}.
		\]
		Thus
		\[
		S_G (u) - S_F (u) = \frac{2}{u}\left(\frac{F^{-1}_3 (u)}{F^{-1}_1(u)} - \frac{G^{-1}_3 (u)}{G^{-1}_1(u)}\right)
		\]
		the inequality $S_G (u) \geq S_F (u)$ holds whenever $\frac{G^{-1}_1}{F^{-1}_1} \geq \frac{G^{-1}_3}{F^{-1}_3}$, and conversely.
	\end{proof}
\end{thm}

The ratio of two quantile functions $\frac{F^{-1}(u)}{G^{-1}(u)}$ and similar ones appearing here and elsewhere in the work, measures the relative difference between the distributions representing them at their 100 $u \%$ points.  It is true for the entire $u$ values in (0, 1) so that when $u = 0.5$ the medians are compared and $\frac{F^{-1}(u)}{G^{-1}(u)} = 1.5$ refers to the fact that the median income of $F$ is 50 \% more than that of $G$.  The ratios $\frac{F^{-1}(u_1)}{G^{-1}(u_2)}$ is also used to compare how income disparities are changing.\\

An alterantive to the Sen index is the Sen-Shorrocks index which measures the incidence and depth of poverty as well as the inequality and satisfies the impartiality axiom, monotonicity, transfer axiom and replication invariance along with various other analytical properties.  The Sen-Shorrocks index is given by
\begin{equation}\label{3.18}
	SS(x, z) = \mu (y) (1 + B(y))
\end{equation}
where $y$ is the realization of the normalized variable $Y= \frac{z - X}{z}$,
\[
\mu (y) = \int_{0}^{z}{\frac{z - x}{z}dF(x)},
\]
and
\[
B(y) = 1 - \frac{2}{\mu (y)} \int_{0}^{z}{\frac{z - x}{z}F(x)dF(x)}
\]
are the mean and Gini index of $Y$ respectively.  Inserting $\mu (y)$ and $B(y)$ in \eqref{3.18}
\begin{eqnarray}\label{3.19}
	SS (z) & = & \frac{2}{z} \int_{0}^{z} {(z - y)(1 - F(y)) dF(y)}\\
	& = & -\frac{2}{z} \int_{0}^{z}{(z - y)\frac{d}{dy}\frac{\left(1 - F(y)\right)^2}{2} dy} \nonumber\\
	& = & \frac{2}{z} \left[\frac{z}{2} - \int_{0}^{z}{\left(1 - F(y)\right)^2 dy}\right], \; \; \text{on integration by parts.}\nonumber
\end{eqnarray}
Setting $u = F(z)$ and $p = F(y)$, \eqref{3.19} simplifies to 
\begin{equation}\label{3.20}
	SS_F (u) = 1 - \frac{1}{F^{-1}(u)} \int_{0}^{u} {(1 - p)^2 dF^{-1}(p)}.
\end{equation}
Integrating by parts, we arrive at the new formula
\begin{equation}\label{3.21}
	SS_F (u) = 1 - (1 - u)^2 - \frac{2}{F^{-1}(u)} \int_{0}^{u} {(1 - p) dF^{-1}(p)}.
\end{equation}
The income distributions can now be ordered using the Sen-Shorrocks index with the aid of the following definition.

\begin{defn}
	We say that income distribution $F$ has less poverty than income distribution $G$ in the sense of $SS(u)$ index denoted by $F \leq_{SS(u)} G$ if $SS_F (u) \leq SS_G (u)$ for all $0 < u < 1$, and strict inequality for at least one $u$.
\end{defn}

The following result examine the implications of the $SS (u)$ order with the inverse stochastic dominance.

\begin{thm}\label{thm3.6}
	If $F^{-1} \geq_1 G^{-1}$, then $G \geq_{SS(u)} F$, and $G \geq_{SS(u)} F \; \Rightarrow \; F^{-1} \geq_2 G^{-1}$.
	\begin{proof}
		\begin{eqnarray}
			F^{-1} \geq_1 G^{-1} \; &\Leftrightarrow& \; F^{-1}(u) \geq G^{-1} (u) \nonumber \label{3.22}\\
			& \Rightarrow& \; \int_{0}^{u}{(1 - p) F^{-1}(p)dp} \geq \int_{0}^{u}{(1 - p) G^{-1}(p)dp} \\
			& \Rightarrow& \; - \frac{2}{F^{-1}(u)} \int_{0}^{u} {(1 - p) F^{-1}(p)dp}  \leq - \frac{2}{G^{-1}(p)} \int_{0}^{u} {(1 - p) G^{-1}(p)dp}. \nonumber \\
			&\Rightarrow& \; 1 - (1 - u)^2 - \frac{2}{F^{-1}(u)} \int_{0}^{u} {(1 - p) F^{-1}(p)dp} \nonumber \\
			&&\leq 1 - (1 - u)^2 - \frac{2}{G^{-1}(u)} \int_{0}^{u} {(1 - p) G^{-1}(p)dp} \nonumber \\
			&\Leftrightarrow& G \geq_{SS(u)} F. \nonumber
		\end{eqnarray}
		
		To seek the converse, we begin with the last step above which can be seen to imply \eqref{3.22}.  Since $\int_{0}^{u}{(1 - p) \left(F^{-1}(p) - G^{-1} (p)\right)dp}$ is less than $\int_{0}^{u}{\left(F^{-1}(p) - G^{-1}(p)\right)dp}$ for all $0 < u < 1$, we have
		\begin{eqnarray*}
			G \geq_{SS(u)} F \; &\Rightarrow& \; \int_{0}^{u}{F^{-1}(p)dp} \geq \int_{0}^{u}{G^{-1}(p)dp} \\
			&\Rightarrow& F^{-1} \geq_2 G^{-1},
		\end{eqnarray*}
		the second order inverse stochastic dominance.
	\end{proof}
\end{thm}

Thus a comparison of the poverty measure would mean a global comparison of the entrie income distribution in the above and similar results proved in this section.  The methodology adopted here is valid to examine the implications of the order pertaining to other poverty measures to inverse stochastic dominance of different orders.

\section{Other associated metrics}

In this section we examine some mesures associated with poverty in relation to the inverse dominance orderings.  The first criterion in this respect is the deprivation profiles introduced by \citet{shorrocks1995revisiting} defined for a distribution $F_D$ of the poverty gap, $\max (z -x, 0)$,
\begin{equation}\label{4.1}
	M(u) = \int_{F^{-1}_D(1 - u)}^{1} {x dF_D(x)} = \int_{1 - u}^{1} {F^{-1}_D(p)dp}.
\end{equation}
The function $M(u)$ depicts various aspects of the pattern in which poverty behaves in various populations.  As an instrument of the amount of deprivation, these profiles can be employed to compare and decide which population is more poor than others.  Obviously
\[
M(u) = \mu_X \left(1 - L_X (1 - u)\right)
\]
where $\mu_X$ is the mean population income and $L_X (u)$ is its Lorenz curve.  When lower deprivation measures are preferred among two distributions $F_D$ and $G_D$, \citet{shorrocks199811} defines $F_D$ to be deprivation dominated over $G_D$, if $M_{F_D} (u) \geq M_{G_D} (u)$ for all $u$ in $[0, 1]$, denoted by $F_D \geq_M G_D$, or
\begin{equation}\label{4.2}
	\int_{1 - u}^{1} {G^{-1}_D(p)dp} \geq \int_{1 - u}^{1} {F^{-1}_D(p)dp}.
\end{equation}
The implication of \eqref{4.2} to ISD can be seen from the following theorem.
\begin{thm}\label{thm4.1}
	We have
	\begin{itemize}
		\item [(i)] $F^{-1}_D \geq_1 G^{-1}_D  \; \Rightarrow \; F_D \geq_M G_D$
		\item [(ii)] If $\frac{M_{F_D} (u)}{M_{G_D} (u)}$ is increasing in $u$, then $F_D \geq_M G_D \; \Rightarrow \; F^{-1}_D \geq_1 G^{-1}_D$.
	\end{itemize}
	\begin{proof}
		The proof (i) follows from the definitions and to prove (ii) we adopt the same method as in Theorem \ref{thm2.1}.  Note that $\frac{M_{F_{D}}}{M_{G_{D}}}$ is the relative deprivation of $F_D$ with respect to $G_D$.
	\end{proof}
\end{thm}

The Shorrock index \eqref{4.1} can be given further insight if we consider the normalized index $M_I (u) = \frac{M(u)}{\mu_X}$.  It is recognized that $M_I$ satisfies all the requirements of a distribution function of a non-negative random variable $Y$ with support $[0, 1]$.  We call this distribution as the deprivation distribution and denote its distribution function by $F_M (x)$.

\begin{ex}
	If $X$ has power distribution $F^{-1}(u) = u^{1/{\beta}}, 0 \leq u \leq 1$, then
	\[
	M_F(u) = \frac{\beta}{\beta + 1} \left[1 - (1 - u)^{\frac{\beta}{\beta + 1}}\right], \; \mu_X = \frac{\beta}{\beta + 1}
	\]
	and
	\[
	M_I (u) = \frac{\beta}{\beta + 1}(1 - u)^{\frac{1}{\beta}} \quad \text{or} \quad F_I (x) = 1 - (1 - x)^{\frac{\beta}{\beta + 1}}.
	\]
	The plot of $M(u)$ and $M_I(u)$ are exhibited in Figure \ref{fig5}.  \hfill \qedsymbol 
	\begin{figure}[H]
		\centering
		\includegraphics[width=0.85\linewidth]{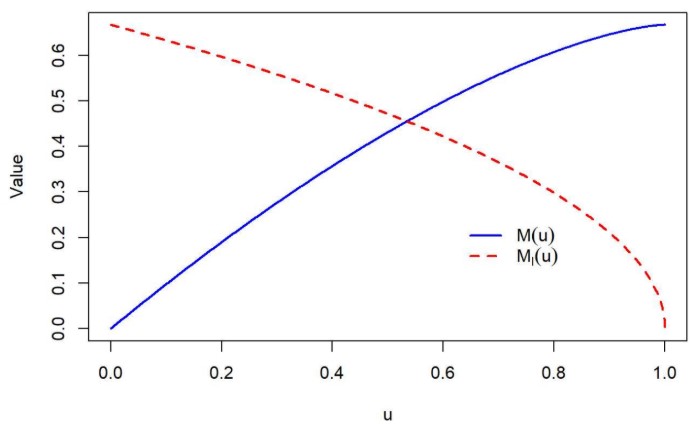}
		\caption{\textit{Plots of $M(u)$ and $M_I (u)$ of power distribution} }
		\label{fig5}
	\end{figure} 
\end{ex}

The distribution $F_M (x)$ is a statement about the poverty in the population with a mean value
\[
\mu_{F_M} = \frac{1 - G^*_{F_M}}{2}
\]
and $G^*_{F_M}$ is the Gini index of $Y$.  In the light of Theorem \ref{thm4.1} and the fact that $F^{-1}_M \geq_1 G^{-1}_M \; \Rightarrow \; \mu_F \geq \mu_G$, we can conclude that
\[
F \geq_M G \; \Rightarrow \; F^{-1}_M \geq_1 G^{-1}_M \; \Rightarrow G^*_{F_M} \leq G^*_{G_M}
\] 
and $G_M$ is the deprivation distribution of $G$.\\

Now, we examine some of the primary measures considered in the previous section.  Of these, the most elementary is the mean income of the poor $m_F (u)$ in \eqref{3.14}.  An order relation among $m(u)$ of $F$ and $G$ is defined by saying that $F$ is smaller than $G$ in mean income of the poor, $F \leq_m G$, if $m_F (u) \leq m_G (u)$ for all $u$ in $(0, 1)$ and strict inequality for at least one $u$.  It follows from this definition that
\[
F \leq_m G \; \Leftrightarrow \; F^{-1} \leq_1 G^{-1}.
\]
This the mean income is a tool that can discriminate global dominance of the income distributions.  Since
\[
GL_F (u) = u \ m_F (u)
\]
where $GL_F (u) = \int_{0}^{u}{F^{-1}(p)dp
}$ is the generalized Lorenz curve
\[
F \leq_m G \; \Leftrightarrow \; F \leq_{GL} G
\]
where $\leq_{GL}$ is the generalized Lorenz order.\\

Considering the income gap ratio \eqref{3.13} we have the following result on ordering $F \geq_{IGR} G$ as $i_F(u) \geq i_G (u)$, for all $u$ in $(0, 1)$ and strict inequality for at least one $u$.

\begin{thm}\label{thm4.2}
	A necessary and sufficient condition for $G \geq_{IGR} F$ is that 
	\[
	\frac{G^{-1}(u)}{F^{-1}(u)} \geq \frac{\int_{0}^{u}{G^{-1}(p)dp}}{\int_{0}^{u}{F^{-1}(p)dp}} \quad \text{for all} \quad 0 < u < 1.
	\]
	If $\frac{\int_{0}^{u}{G^{-1}(p)dp}}{\int_{0}^{u}{F^{-1}(p)dp}} \geq 1$, then $G \geq_{IGR} F \; \Rightarrow \; G^{-1} \geq F^{-1}$.
	\begin{proof}
		From \eqref{3.13},
		\[
		i_F (u) = 1 - \frac{1}{u F^{-1}(u)}\int_{0}^{u} {F^{-1}(p)dp}.
		\] 
		Hence
		\[
		\left(1 - i_F (u)\right)u - \left(1 - i_G (u)\right) u = \frac{G^{-1} (u) \int_{0}^{u} {F^{-1}(p)dp} - F^{-1} (u) \int_{0}^{u} {G^{-1}(p)dp}}{F^{-1} (u) G^{-1} (u)} 
		\]
		so that
		\begin{eqnarray*}
			i_G (u) \geq i_F (u) \; &\Leftrightarrow& \; \left(1 - i_F (u)\right)u - \left(1 - i_G (u)\right)u \geq 0 \\
			&\Leftrightarrow& \; G^{-1} (u) \int_{0}^{u} {F^{-1}(p)dp} - F^{-1} (u) \int_{0}^{u} {G^{-1}(p)dp} \geq 0 \\
			&\Leftrightarrow& \; \frac{G^{-1}(u)}{F^{-1}(u)} \geq \frac{\int_{0}^{u}{G^{-1}(p)dp}}{\int_{0}^{u}{F^{-1}(p)dp}}.
		\end{eqnarray*}
		From the above, it is clear that $\frac{\int_{0}^{u}{G^{-1}(p)dp}}{\int_{0}^{u}{F^{-1}(p)dp}}$ is increasing and this along with this ratio greater than unity establish that 
		\[
		G \geq_{IGR} F \; \Rightarrow \; G^{-1} \geq_1 F^{-1}
		\]
		by Theorem \ref{thm2.1}.  
	\end{proof}
\end{thm}
\begin{ex}
	Consider $F^{-1}(u) = u$ and $G^{-1}(u) = u + u^2, \; 0 < u < 1$.  Then $\frac{G^{-1}(u)}{F^{-1}(u)} = 1 + u$, which is strictly increasing, and $G^{-1}(u) > F^{-1}(u), \; 0 < u < 1$.  Now 
	\[
	\int_{0}^{u}{F^{-1}(p)dp} = \frac{u^2}{2} \quad \text{and} \quad \int_{0}^{u}{G^{-1}(p)dp} = \frac{u^2}{2} + \frac{u^3}{3}.
	\]
	Therefore, 
	\[
	\frac{\int_{0}^{u}{G^{-1}(p)dp}}{\int_{0}^{u}{F^{-1}(p)dp}} = \frac{\frac{u^2}{2} + \frac{u^3}{3}}{\frac{u^2}{2}} = 1 + \frac{2 u}{3}.
	\]
	Clearly, 
	\[
	\frac{G^{-1}(u)}{F^{-1}(u)} = 1 + u \; > \; \frac{\int_{0}^{u}{G^{-1}(p)dp}}{\int_{0}^{u}{F^{-1}(p)dp}} = 1 + \frac{2 u}{3} \; > 1.
	\]
	Also, using \eqref{3.13} we have
	\[
	i_F (u) = 1 - \frac{\frac{u^2}{2}}{u^2} = \frac{1}{2} \quad \text{and} \quad i_G(u) = 1 - \frac{\frac{u^2}{2} + \frac{u^3}{3}}{u(u + u^2)} = \frac{1}{2} + \frac{u}{6(1 + u)},
	\]
	verifies strict IGR dominance.
\end{ex}
\begin{rem}
	The reverse implication of the second assertion in Theorem \ref{thm4.2} is not necessarily always true.  For example, consider $F^{-1}(u) = u$ and $G^{-1}(u) = \sqrt{u}, \; 0 < u < 1$, verifying that $G^{-1}(u) \geq F^{-1}(u)$, with $\int_{0}^{u}{F^{-1}(p)dp} = \frac{u^2}{2}$, and $\int_{0}^{u}{G^{-1}(p)dp} = \frac{2}{3}u^{3/2}$.  Then $\frac{\int_{0}^{u}{G^{-1}(p)dp}}{\int_{0}^{u}{F^{-1}(p)dp}} = \frac{4}{3 \sqrt{u}} \geq 1, \; 0 < u < 1$.  Also, $i_F (u) = 1 - \frac{u^2/2}{u^2} = \frac{1}{2}$ and $i_G (u) = 1 - \frac{(2/3)u^{3/2}}{u \sqrt{u}} = \frac{1}{3}$, and therefore $i_G(u) \leq i_F (u)$.  Hence $G^{-1} \geq_1 F^{-1} \not\Rightarrow G \geq_{IGR} F$.
	\end{rem}

Finally we have the Gini index for the poor given in \eqref{3.15}
\begin{eqnarray*}
	g_F (u) &=& 1 - \frac{2}{u^2 m_F (u)} \int_{0}^{u} {(u - p)F^{-1}(p)dp} \\
	&=& 1 - \frac{2}{u} \frac{F^{-1}_3 (u)}{F^{-1}_2 (u)}.
\end{eqnarray*}

\begin{defn}
	The Gini index for the poor in $F$ is smaller than Gini index for poor in $G$, $F \leq_{GI} G$ if $g_F (u) \leq g_G (u)$ fro all $u$ in $(0, 1)$ and strict inequality for at least one $u$.
\end{defn}

On the basis of the above definition, we have the next theorem linking $\leq_{GI}$ with ISD.  The proof is similar to that of Theorem \ref{thm4.2} and therefore, omitted.

\begin{thm}
	A necessary and sufficient condition for $G \leq_{GI} $ is that $\frac{G^{-1}_2(u)}{F^{-1}_2(u)} \geq \frac{G^{-1}_3(u)}{F^{-1}_3(u)}$ for all $u$ in $(0, 1)$.  Further if $G^{-1} >_3 F^{-1}$, then 
	\[
	G \leq_{GI} F \; \Leftrightarrow \; G^{-1} \leq_2 F^{-1}.
	\]
\end{thm}

\section{Conclusion}

The objective of the present work was to prove some new properties of the inverse stochastic dominance of order $n$ concerning two income distributions.  Since an income distribution can be characterized in terms of its quantile function, the ISD considered here is linked to various functions used in the measurement of poverty.  There has been lesser attention in the employment of quantile-based poverty meaures in literature and its impact on ISD and hence our work forms a preliminary investigation in this direction.  The conditions under which stochastic ordering of additively separable aggregate poverty metrics are equivalent to ISD of various orders are established with implications to the FGT and CHU measures.  Similar results were obtained for rank based measures like Sen index and Sen-Shorrocks index.  We have also investigated the link between ISD and other concepts such as deprivation profiles of \citet{shorrocks1995revisiting}, mean income of the poor, income gap ratio and Gini index for the poor.  Although explained in the context of poverty analysis in economics, the theoretical results presented here and their mathematical extensions will be of interest in the theory of majorization and stochastic orderings in probability and statistics.  Further, the quantiles and their integrated versions at the left tail appear in important concepts in reliability, risk analysis, etc. so that any results about ISD will have poterntial implicaitons to them also have motivated the present investigation.


\section*{Data Availability Statement}
Data sharing is not applicable to this article as no new data were created or analyzed in this study.


\section*{Conflict of interest statement}
On behalf of all authors, the corresponding author states that there is no conflict of interest.

\bibliographystyle{apalike}
\bibliography{myref} 

\end{document}